\documentclass[aps,prl,twocolumn, superscriptaddress]{revtex4-2}
\pdfoutput=1
\usepackage{graphicx}
\usepackage{grffile}
\usepackage{dcolumn}
\usepackage{bm,amssymb,amsmath}
\usepackage[pdftex]{hyperref}
\hypersetup{colorlinks=true,citecolor=blue,linkcolor=red,urlcolor=blue}
\usepackage[all]{hypcap}
\usepackage{color}
\definecolor{red}{rgb}{0.8, 0.0, 0.0}
\definecolor{blue}{rgb}{0.06, 0.2, 0.65}
\definecolor{green}{rgb}{0,0.6,0}

\begin{document}
\title{Intermittent bursts of ions in atom probe tomography}
\author{Tero Mäkinen}
\email{tero.j.makinen@aalto.fi}
\affiliation{Aalto University, Department of Applied Physics, PO Box 15600, 00076 Aalto, Espoo, Finland}
\author{Aslam Shaikh}
\affiliation{Aalto University, Department of Applied Physics, PO Box 15600, 00076 Aalto, Espoo, Finland}
\author{Marouane Mejres}
\affiliation{Univ. Rouen Normandie, INSA Rouen Normandie, CNRS, Normandie Univ., GPM UMR 6634, F-76000 Rouen, France}
\author{Allisson Saiter-Fourcin}
\affiliation{Univ. Rouen Normandie, INSA Rouen Normandie, CNRS, Normandie Univ., GPM UMR 6634, F-76000 Rouen, France}
\author{Nicolas Delpouve}
\affiliation{Univ. Rouen Normandie, INSA Rouen Normandie, CNRS, Normandie Univ., GPM UMR 6634, F-76000 Rouen, France}
\author{Fran\c cois Vurpillot}
\affiliation{Univ. Rouen Normandie, INSA Rouen Normandie, CNRS, Normandie Univ., GPM UMR 6634, F-76000 Rouen, France}
\author{Mikko J. Alava}
\affiliation{Aalto University, Department of Applied Physics, PO Box 15600, 00076 Aalto, Espoo, Finland}
\affiliation{NOMATEN Centre of Excellence, National Center for Nuclear Research, ul. A. Soltana 7, 05-400 Swierk/Otwock, Poland}
\author{Ivan V. Lomakin}
\affiliation{Aalto University, Department of Applied Physics, PO Box 15600, 00076 Aalto, Espoo, Finland}
\date{\today}

\begin{abstract}
Atom probe tomography (APT) provides three-dimensional compositional maps at near-atomic resolution, but its accuracy is limited by the dynamics of field evaporation.
Here we show that ion emission in APT occurs in intermittent bursts with strong spatiotemporal correlations. High-field atoms act as pinning sites whose depinning triggers avalanches of evaporation. These cascades extend up to $10^3$ evaporated atoms and display dynamics consistent with Hawkes processes. A minimal branching-process model captures the burst statistics, while simulations of a binary alloy reveal logarithmic kinetic roughening of the evaporation front, consistent with extremal depinning in two dimensions with long-range elasticity.  These results demonstrate that field evaporation is governed by avalanche dynamics with universal features, calling for a fundamental revision of APT reconstruction methods.
\end{abstract}

\maketitle

\begin{figure}[tb!]
	\centering
	\includegraphics[width=\columnwidth]{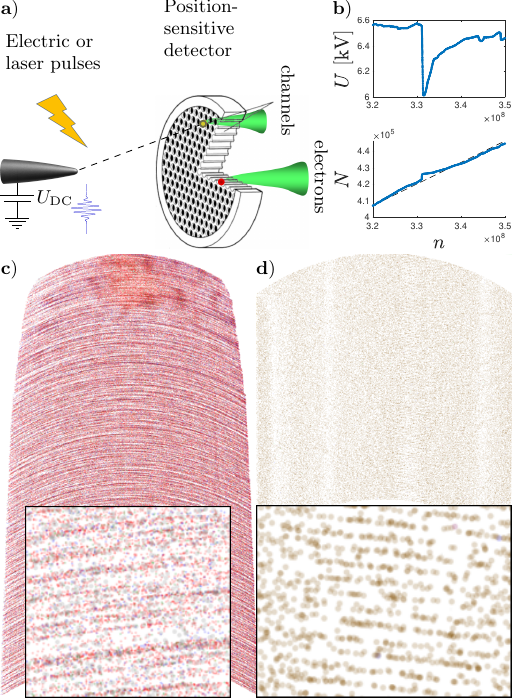}
	\caption{
    \textbf{a})~A schematic representation of the experimental setup, showing how the ions get evaporated and travel to the detector channels, where they get detected by the emitted electrons.
    \textbf{b})~The voltage~$U$~(top) and the number of detector hits~$N$~(bottom) as a function of the number of voltage pulses~$n$ during a burst. The dashed line corresponds to the average detector hit rate.
    \textbf{c})~The reconstructed volume of a metallic glass (and a zoomed-in view), showing the reconstruction artefacts arising from the bursty evaporation.
    \textbf{d})~The reconstructed volume of pure Ni, the zoomed-in view showing the clear [002] atomic planes. Here the line-like features reflect coordinated evaporation at terrace edges and are not reconstruction artefacts.
    }
	\label{fig:intro}
\end{figure}

Atom probe tomography (APT)~\cite{gault2021atom} is a cutting-edge technique for nanoscale material characterization. 
In this method, atoms on the surface of a sharp needle-shaped specimen are ionized by an intense electric field and projected onto a position-sensitive detector~(Fig.~\ref{fig:intro}a), in order to try to reconstruct
the original atomic arrangement from the detector positions and hit times.
It uniquely combines atomic-scale chemical analysis with three-dimensional imaging, enabling insight into 
nanoscale compositional inhomogeneities~\cite{di2019compositional, jenkins2020reflections, hu2022application, zhou2022revealing}, 
defect structures~\cite{gault2018interfaces, schweinar2020probing, zhou2022revealing}, and 
local chemical environments~\cite{marquis2010applications, lin2024developing}. 
This makes APT especially popular for studying advanced functional materials, interfaces, and alloys.

APT assumes that atoms evaporate independently and uniformly, \emph{one atom at a time}, so that the detector hit sequence approximates a Poisson process. Yet correlated multihit bursts have long hinted that evaporation is not purely Poissonian~\cite{de2007correlated}, but exhibits correlations in space and time.
These bursts (Fig.~\ref{fig:intro}b) introduce severe complications, leading to detector pile-up, deadtime losses, and compositional bias~\cite{meisenkothen2015effects, costa2012advance, thuvander2013reduction, peng2018detection, thuvander2011quantitative, ndiaye2023surface, ndiaye2024isotopic}. 
APT critically depends on the reconstruction of the three-dimensional atomic positions from the detector data. Current state-of-the-art approaches, such as the wide field-of-view reconstruction method~\cite{geiser2009wide, gault2011advances}, use geometric projection that allows the conversion of detector hit times and positions into spatial coordinates, making routine reconstructions feasible. 
Thus, collective evaporation undermines the spatial fidelity of APT reconstructions, degrading both depth and lateral resolution~\cite{klaes2022analytical, vurpillot2001new, gault2022reflections} (Fig.~\ref{fig:intro}c,d).

We demonstrate that field evaporation exhibits strong spatiotemporal correlations, with bursts spanning orders of magnitude in time and significant distances in space. Using statistical physics concepts, we connect APT ion emission to branching processes with spatiotemporal correlations and elastic interface roughening. Thus we identify universal avalanche dynamics in field evaporation.

\emph{Methods}---%
To investigate the complexity we confront real data with a minimal model.
The experimental data is from a APT measurement (see Fig.~\ref{fig:intro}a) of a MgCuY(Mn) metallic glass specimen (experimental procedure detailed in the End Matter). 
The reconstructed sample shows clear artefacts---concentrations of atoms into specific planar surfaces instead of the actual glassy structure (Fig.~\ref{fig:intro}c).
These features have no structural origin and arise purely from bursty evaporation dynamics.
They can be seen to correspond to depth errors of several nanometers.
In the crystalline Ni sample (Fig.~\ref{fig:intro}d), line-like features instead originate from coordinated evaporation of atoms at terrace edges. This time-bunching leads to a common reconstructed depth but reflects a real surface process instead of reconstruction artefacts.
The dataset consists of detector hits (also called events, number of which is denoted by~$N$), their atomic species, detector coordinate $\bm{r} = \left[\begin{matrix} x \\ y \end{matrix}\right]$, and the number of voltage pulses~$n$ applied before this detector hit---corresponding to the time variable.
We also consider the detector distance~$\Delta r = \| \bm{r}_j - \bm{r}_i \|$ between $i$th and $j$th detector hit ($j > i$), as well as the pulse interval $\Delta n = n_{j} - n_{i}$ and the sequence number $s$ (the index of the evaporated atom in a sequence) and the sequence interval $\Delta s = j - i$.
The average detector hit rate is
$\left\langle \frac{\mathrm{d} N}{\mathrm{d} n} \right\rangle = 1.3 \cdot 10^{-3}$ but there are fluctuations around this value~(see Fig.~\ref{fig:intro}b).

In addition to the experimental dataset, we simulate a minimal example of a binary alloy
using the Robin--Rolland model~\cite{rolland2015meshless}. The alloy consist of two atomic species with different required evaporation fields to mimic the atomic heterogeneity in the experiments (i.e.~a simplified version of the experimental system where Mg, Cu, Y, and Mn have different evaporation fields). The simulation data consist of an ordered set of detector coordinates~$\bm{r}$ and the corresponding atomic species. 
Due to differences in the system size and detector distance, the simulation and experimental units are not interchangeable.
From these we compute all the same quantities as in the experiments, except for $n$, as in the simulations we only have a sequence of evaporations and no explicit concept of time.\\

\begin{figure}[tb!]
	\centering
    \includegraphics[width=\columnwidth]{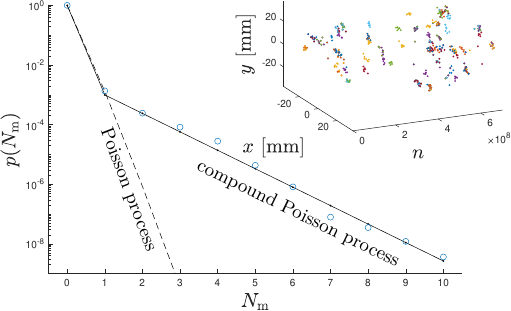}
	\caption{The probability distribution of number of hits~$N_{\rm m}$ to the detector during a single voltage pulse. The black dashed line corresponds to a Poisson process, and the black line to a Poisson process compounded with a Galton--Watson branching process.
    The inset shows the detector positions~$(x,y)$ and occurrence pulse numbers~$n$ of the multihits with $N_{\rm m} \geq 6$, showing strong clustering.
    }
	\label{fig:multihits}
\end{figure}

\emph{Multihit bursts}---%
The distribution of the number of atoms~$N_{\rm m}$ detected during detector multihits (Fig.~\ref{fig:multihits}) deviates strongly from Poisson statistics. Instead, it follows the compound form expected when each primary evaporation event from a Poisson process can trigger secondary events with probability~$p_{\rm b}$ in a branching process (see End Matter for derivation). 
Fits to the observed data (solid black line in Fig.~\ref{fig:multihits}) give $p_{\rm b} \approx 0.24$, implying that each evaporated atom has a 24~\% chance of triggering another evaporation within the same pulse. Spatial clustering of multihits on the detector (inset of Fig.~\ref{fig:multihits}) confirms that the correlated atoms originate from nearby sites, pointing to localized cascades. See Ref.~\cite{supplementary} for additional analysis of the multihits.\\

\begin{figure}[tb!]
	\centering
	\includegraphics[width=\columnwidth]{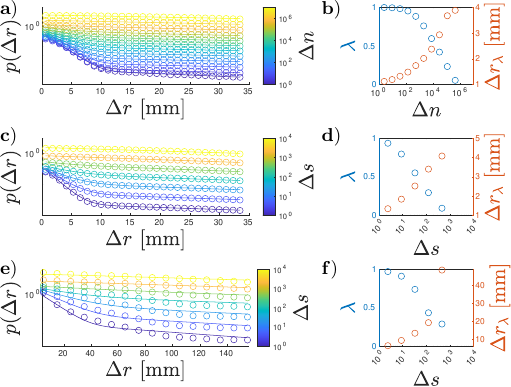}
	\caption{\textbf{a})~The distribution of detector distances~$\Delta r$ in different pulse number interval windows~$\Delta n$. The distributions for windows larger than the smallest one are unnormalized for the clarity of the presentation. The lines are fits to Eq.~\ref{eq:double_exp_dist}.
    \textbf{b})~The evolution of the~$\lambda$ and $\Delta r_\lambda$ parameters of Eq.~\ref{eq:double_exp_dist} as a function of the pulse number interval.
    \textbf{c})~Same as panel~a but for the sequence number interval~$\Delta s$ windows.
    \textbf{d})~Same as panel~b but for the sequence number intervals.
    \textbf{e})~Same as panel~c but for the simulations.
    \textbf{f})~Same as panel~d but for the simulations.
    }
	\label{fig:correlation}
\end{figure}

\emph{Spatiotemporal correlations}---%
To extend our consideration beyond single pulses, we look at the distribution of detector distances~$\Delta r$ between hits occurring at pulse interval~$\Delta n$ (Fig.~\ref{fig:correlation}a).
At short pulse intervals the short distances are clearly more prevalent, while at longer distances and pulse intervals the events become uncorrelated. This reveals a two-component form consisting of correlated and uncorrelated evaporations (lines in Fig.~\ref{fig:correlation}a)
\begin{equation} \label{eq:double_exp_dist}
    p(\Delta r) = \frac{\lambda}{\Delta r_{\lambda}} e^{- \frac{\Delta r}{\Delta r_{\lambda}}}
    + \frac{1-\lambda}{\Delta r_{\rm U}} e^{- \frac{\Delta r}{\Delta r_{\rm U}}}
\end{equation}
where $\lambda$ is the fraction of correlated evaporations, $\Delta r_\lambda$~the correlation length of this process, and $\Delta r_{\rm U}$ the large characteristic lengthscale for uncorrelated evaporations.
The correlated fraction $\lambda$ is close to unity at short intervals (Fig.~\ref{fig:correlation}b) and goes to zero only after $10^6$~pulses. The correlation length $\Delta r_\lambda$ grows with pulse interval (Fig.~\ref{fig:correlation}b), showing that bursts expand spatially as they persist.

Viewed in “natural time”~\cite{varotsos2011natural} (sequence number~$s$), these correlations follow the same form in both experiments (Fig.~\ref{fig:correlation}b,c) and simulations (Fig.~\ref{fig:correlation}d,e), vanishing only after $\Delta s \sim 10^3$---showing that the correlations extend to truly remarkable scales. The persistence of correlations over such long intervals indicates
cascades of triggered evaporation events governed by a self-exciting memory kernel---a renewal-type process of which the Hawkes process~\cite{hawkes1971spectra} is the simplest (linear) example.
We have verified that the strong correlations arise from the multicomponent nature of the system (see Ref.~\cite{supplementary}), although some correlations can be seen also in single-component ones.\\

\begin{figure}[t!]
	\centering
	\includegraphics[width=\columnwidth]{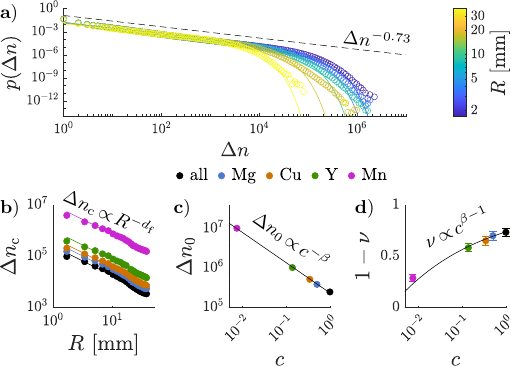}
	\caption{\textbf{a})~The pulse interval distribution in the experiments where different sized spatial regions (radius~$R$) are considered. The solid lines are fits to~Eq.~\ref{eq:waiting_time_dist} and the dashed line shows the pure power-law behavior with the fitted exponent.
    \textbf{b})~The cutoff of Eq.~\ref{eq:waiting_time_dist} as a function of the radius~$R$ for the different atomic species. The solid lines indicate a power-law scaling with $d_{\rm f} = 1.16$.
    \textbf{c})~The prefactor of the power-law scaling of the cutoff scale of Eq.~\ref{eq:waiting_time_dist} as a function of the concentration of the atomic species~$c$. The solid line indicates a power-law scaling with $\beta = 0.78$.
    \textbf{d})~The value of the exponent of Eq.~\ref{eq:waiting_time_dist} as a function of the concentration of the atomic species~$c$. The solid line indicates a power-law scaling for~$\nu$ with $\beta = 0.78$.
    }
	\label{fig:omori}
\end{figure}

\emph{Waiting time distributions}---%
The Hawkes process combines a background (Poissonian) rate $\omega$ and triggering from previous hits with kernel $\Phi$. This gives the local event rate
\begin{equation} \label{eq:hawkes}
    \Omega(\bm{r}, n) = \omega + \sum_i \Phi(\| \bm{r} - \bm{r}_i \|, n - n_i)
\end{equation}
where the index $i$ runs over all $n_i < n$, and the detector hits arise from a Poisson process with the local rates $\Omega(\bm{r}, n)$.
For simplicity we choose a separable kernel $\Phi(\Delta r, \Delta n) = p_{\rm b}^\Phi \Phi_{\bm{r}}(\Delta r) \Phi_n(\Delta n) H(\Delta n)$ where $p_{\rm b}^\Phi$ is a branching ratio representing the total number of triggered hits and $H$ the Heaviside step function. To reproduce the long-range temporal correlations we choose a power-law temporal kernel $\Phi_n \propto (\Delta n + c_{\Phi})^{-\varrho}$ where 
$c_{\Phi}$ is a regularization constant to avoid the divergence at $\Delta n = 0$.

We note that a known example of a Hawkes process with power-law kernels is the epidemic-type aftershock sequence (ETAS) model~\cite{ogata1988statistical, ogata1998space} of earthquakes (see Ref.~\cite{supplementary}). A key difference between our system and earthquakes is the absence of a scale-free size distribution (Gutenberg–-Richter law~\cite{gutenberg1956earthquake}).
We hypothesize that this is due to the short extent of the spatial kernel not allowing for spatially extended bursts.
Additionally, the process of Eq.~\ref{eq:hawkes} is equivalent to continuous time random walks~\cite{helmstetter2002diffusion}, and this connection is discussed in more detail in Ref.~\cite{supplementary}.

The quantity we want to consider here is the waiting time (or pulse interval) distribution within spatial windows of radius~$R$ on the detector. The process of Eq.~\ref{eq:hawkes} is known to
give the full waiting-time distribution~\cite{baro2013statistical, makinen2020collective}
\begin{equation} \label{eq:waiting_time_dist} 
    p(\Delta n) \propto \Delta n^{-(1-\nu)} \exp\left( - \frac{\Delta n}{\Delta n_{\rm c}} \right) ,
\end{equation} 
where the exponent $1-\nu$ relates to the underlying~$\varrho$ exponent  
through $\varrho = 1 + \nu$~\cite{sornette1999renormalization} (see Ref.~\cite{supplementary} for more details). The finite-size cutoff $\Delta n_{\rm c}$ scales with radius $R$ of the considered region as $\Delta n_{\rm c} = \Delta n_0 R^{- d_{\rm f}}$ where $\Delta n_0$ is a prefactor and $d_{\rm f}$
an exponent for the scaling with the spatial window, which we interpret as the fractal dimension of the correlated cluster. 
Our data follows Eq.~\ref{eq:waiting_time_dist} extremely well (Fig.~\ref{fig:omori}a), with  
$1-\nu = 0.73$, a value typical of near-critical triggering cascades~\cite{crane2008robust} (although consistency alone does not establish near-criticality). 
Small deviations from the exponential tail behavior reflect fluctuations in the background event rate (see Ref.~\cite{supplementary}). 
The observed fractal dimension $d_{\rm f} \approx 1.16$ (Fig.~\ref{fig:omori}b) is smaller than the value of 2 for a non-interacting Poisson process in the larger area, reflecting enhanced productivity with increasing region size. 

One can also perform the same analysis for species-resolved waiting times (see Ref.~\cite{supplementary} for additional figures), and see that while the fractal dimension is consistent across species, the prefactor shows concentration-dependent scaling $\Delta n_0 \propto c^{-\beta}$ with $\beta \approx 0.78$ (Fig.~\ref{fig:omori}c). 
Assuming that the evaporation rate is proportional to the concentration $\langle \Delta n \rangle^{-1} \sim c$ and that the average pulse interval scales with $R$ in the same manner as $\Delta n_{\rm c}$ does, one can derive (see Ref.~\cite{supplementary} for full derivation) a species-dependent scaling $\nu \propto c^{\beta-1}$ for the exponent, which matches well our data (Fig.~\ref{fig:omori}d).

This mirrors the "dressed" aftershock behavior in seismology~\cite{sornette1999renormalization, helmstetter2002diffusion, helmstetter2003mainshocks, helmstetter2004properties, saichev2004anomalous, hainzl2008dependence, gu2013triggering, davidsen2015generalized} where overlapping aftershock sequences effectively reduce the observed (renormalized) exponent $1 - \nu$. The underlying, or bare, exponent characterizing an isolated triggering kernel does not depend on concentration and the observed dependence of~$\nu$ reflects only the rate-mixing effect that makes high-concentration species disproportionately visible in the decay.

The continuous variation of $\nu(c)$ might suggest an analogy with multifractal stress activation~(MSA) models~\cite{sornette2005multifractal, ouillon2005magnitude, ouillon2009multifractal, tsai2012new}, which also predict non-universal exponents. However, field evaporation does not exhibit the key mechanisms underlying MSA: magnitude-dependent triggering and stress-history-dependent activation dynamics. While it does display long-range temporal correlations via branching (Hawkes-type memory), the observed exponent variation in $\nu(c)$ arises from statistical mixing of overlapping cascades rather than multifractal stress activation.

The results instead suggest that a multitype Hawkes process~\cite{hawkes1971spectra} would be the best theoretical framework. It expands Eq.~\ref{eq:hawkes} to
$
    \Omega_i(\bm{r}, n) = \omega_i + \sum_j \sum_{k_j} \Phi_{ij}(\| \bm{r} - \bm{r}_{k_j} \|, n - n_{k_j})
$
where $i$ and $j$ denote the different atomic species (here Mg, Cu, Y, and Mn), and $k_j$ indexes the evaporation events of species $j$. Assuming equal spatial and temporal kernels, but branching ratios dependent on the species pair, i.e.~$\Phi_{ij} = p_{{\rm b}, ij}^\Phi \Phi_{\bm{r}} \Phi_n$, combines the effects of inter- and intraspecies triggering into these branching ratios. 
We now have made initial estimates of $\omega_i$ and $p_{{\rm b}, ij}^\Phi$ based on our data (see Ref.~\cite{supplementary}). They show $\omega_i \propto c_i$, as expected, and strong variations in the values of $p_{{\rm b}, ij}^\Phi$ (from below 0.01 to 0.63). The effect of atomic heterogeneities is clear: an evaporation of Mg or Cu is likely to trigger evaporation of other ions, and an evaporation of Y or Mn is unlikely to trigger evaporation of Mg or Cu.\\

\begin{figure}[tb!]
	\centering
	\includegraphics[width=\columnwidth]{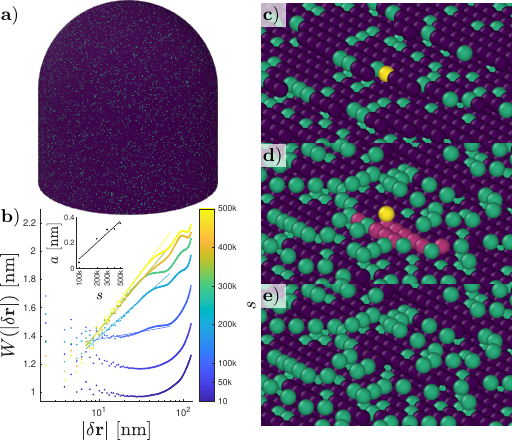}
	\caption{
    \textbf{a})~The simulated sample, showing the higher evaporation field atoms in green and the lower field atoms in blue.
    \textbf{b})~The local surface roughness (Eq.~\ref{eq:roughness}) as a function of the distance $| \delta \bm{r} |$ from the simulations at different $s$ indicated by the plot color. The lines are fits to logarithmic behavior $W \sim \ln | \delta \bm{r} |$. The inset shows the prefactor~$a$ of the logarithmic behavior of the roughness as a function of the sequence number~$s$. The line is a fit to logarithmic behavior $a \sim \ln s$.
    \textbf{c})~Zoomed-in view of the simulated surface before evaporations, showing the low evaporation field atoms (blue), high evaporation field atoms (green), and the high evaporation field atom we focus on (yellow).
    \textbf{d})~After the low-field atoms have evaporated, the surface has roughened and some low-field atoms (pink) are pinned by the atom of focus (yellow).
    \textbf{e})~Immediately after the atom of focus (yellow) has evaporated, the pinned atoms (pink) evaporate.
    }
	\label{fig:geometric}
\end{figure}

\emph{Surface roughening and extremal dynamics}---%
The evaporation of the specimen in APT can be thought of as the propagation of a 2D interface or an evaporation front---identified as those atoms with low coordination numbers---through 3D space, analogous to an erosion process~\cite{habenicht1999nanometer}. Physically, high-evaporation-field atoms act as pinning sites, locally halting the front. 
As the simulations allow direct access to the evolving geometry of the sample surface, we compute the surface roughness 
\begin{equation} \label{eq:roughness}
W\left( | \delta \bm{r} | \right) = \sqrt{ \left\langle \left( \hat{h}(\bm{r} + \delta \bm{r}) - \hat{h}(\bm{r}) \right)^2 \right\rangle_{\bm{r}} }
\end{equation} 
where $\hat{h}(\bm{r}) = h(\bm{r}) - h_{\rm HS}(\bm{r})$ denotes the deviation of the interface height from the ideal hemispherical shape~$h_{\rm HS}$ (Fig.~\ref{fig:geometric}a).
After an initial flat surface at low $s$, the advancing evaporation front roughens logarithmically (Fig.~\ref{fig:geometric}b), i.e.~
$
    W\left( | \delta \bm{r} | \right) \sim a \ln |\delta r|
$
with prefactor $a$ itself growing as $a \sim \ln s$ (inset of Fig.~\ref{fig:geometric}b). 
This is characteristic of interfaces at marginal stability in 2+1 dimensions with long-range interactions~\cite{alava2006statistical, zapperi1997first}, formally resembling the Edwards–-Wilkinson universality class at its upper critical dimension~\cite{majaniemi1996kinetic}.

Eventual local depinning triggers cascades of evaporation, producing the observed patterns. 
This can be seen directly on the simulated sample surface. A high field atom (yellow in Fig.~\ref{fig:geometric}c) sits on a relatively flat surface. Initially, the low-evaporation field atoms (dark blue in Fig.~\ref{fig:geometric}d) get evaporated, roughening the surface and pinning other low-field atoms below (pink in Fig.~\ref{fig:geometric}d) the high field ones.
After the high-field atom evaporates, the pinned low-field atoms immediately evaporate (Fig.~\ref{fig:geometric}e). 
This extremal dynamics picture links the statistical avalanche framework to the evolving geometry of the specimen surface.\\

\emph{Conclusions}---%
Field evaporation as a mechanism is not a uniform stochastic process but a correlated avalanche phenomenon. Bursts (spanning around a thousand evaporations and a million pulses) obey branching-process statistics, spatiotemporal triggering described by Hawkes processes, and logarithmic roughening.  
Accurately determining the atom-specific branching ratios in the multitype Hawkes process model described here will be crucial for connecting microscopic composition to macroscopic evaporation dynamics, and is an important direction for further work.

The avalanche statistics extracted here also provide direct handles for uncertainty quantification in APT reconstruction. Temporal clustering imposes species-dependent depth uncertainties (set by the width of the waiting-time distribution) while lateral uncertainties are bounded by the spatial triggering kernel and its fractal dimension. These descriptors quantify how correlated cascades distort reconstructed positions and offer species-aware uncertainty estimates even without modifying the reconstruction algorithm.

These universal features of extremal depinning directly challenge the assumption of independent evaporation that underlies current APT reconstructions. Incorporating spatiotemporal correlations into next-generation reconstruction algorithms---e.g.~through kernels that couple temporal and spatial proximity (effectively reordering the order-of-arrival sequence)---will be essential to achieve accurate structural and compositional maps. Our findings demonstrate that avalanche dynamics are a fundamental property of field evaporation in multicomponent systems (see Ref.~\cite{supplementary} for results from additional experiments), and we do not think that specific experimental conditions (detection rate, small variations in temperature) play a large role in the phenomena observed. However, lowering the detection rate might help to identify the exact form of the triggering kernel. The interplay between atomic-scale heterogeneity in evaporation fields and long-range elastic interactions inevitably gives rise to correlated bursts. Recognizing this is essential: it establishes that correlated emission cascades are an intrinsic feature of the APT process, rather than a removable source of noise. This perspective not only redefines the physical foundations of field evaporation but also provides a framework for developing reconstruction methodologies that faithfully account for the collective nature of ion emission. 

\section*{Acknowledgments}
\begin{acknowledgments}
The authors acknowledge Loïc Perrière (ICMPE, CNRS-UPEC, Thiais, France) and Yannick Champion (Univ. Grenoble Alpes, CNRS, SIMaP, France) for the synthesis and provision of the metallic glass MgCuY(Mn).
M.J.A. acknowledges support from the European Union Horizon 2020 research and innovation program under Grant Agreement No.~857470 and from European Regional Development Fund via Foundation for Polish Science International Research Agenda PLUS programme Grant No. MAB PLUS/2018/8. 
M.J.A. acknowledges support from the Academy of Finland (Center of Excellence program, 278367 and 317464) and the Finnish Cultural Foundation. 
T.M. and M.J.A. acknowledge the support from FinnCERES flagship (Grant No.~151830423), Business Finland (Grants No.~211835, No.~211909, and No.~211989), and Future Makers programs. 
I.V.L. and A.S. acknowledge the funding from Academy of Finland (341440 and 346603).
The authors acknowledge the computational resources provided by the Aalto University School of Science “Science-IT” project.
\end{acknowledgments}


%


\section{End matter}

\subsection{Specimen and APT analyzing  procedure}

The experiments reported in this article were conducted on a Mg${}_{50.6}$Cu${}_{34.7}$Y${}_{13.9}$(Mn$_{0.7}$) alloy. The high purity metals (concentrations exceeding 99.9~wt.\%) were first mixed and melted by electromagnetic induction in a water-cooled copper crucible under a controlled He atmosphere. The metallic glass was then produced using planar flow melt spinning with a quenching rate of approximately $10^6$~K/s, resulting in ribbons with a thickness of about 30 to 50~µm, a width of approximately 3~cm, and a length of about 30~cm. The amorphous nature of the material was confirmed through x-ray diffraction. Standard textbook specimen preparation~\cite{gault2021atom} was used in this study. Here, APT specimens were prepared by focused ion beam  milling using a Helios~5UX equipped with a Ga source and coupled to a scanning electron microscope. They were evaporated using a Cameca~LEAP~5000~XS instrument at a temperature of 50~K with voltage pulses (pulse repetition frequency of 200~kHz, pulse fraction of 20~\%, detection rate of 0.2~\%). The three-dimensional (3D) reconstructions were carried out using IVAS~3.8.16 software and the data was further processed using GPM3dSoft.
Only detector hits corresponding to the mass ranges defined by the peaks of the mass distribution (corresponding to charge states Mg$^+$, Mg$^{2+}$, Cu$^+$, Y$^{2+}$, Y$^{3+}$, and Mn$^{2+}$) are considered, and the rest of the data are discarded as background noise.\\

All experiments were performed in voltage-pulsed mode at low base temperature and low detection rate, minimizing random multihits from independent Poissonian events. In this regime, high multihit counts originate predominantly from triggered cascades. Across several materials measured under comparable conditions (see Ref.~\cite{supplementary}), we observe consistent correlation ranges, indicating that the extracted parameters are robust to modest changes in pulse fraction or base temperature within standard APT operation. Importantly, the same cascade statistics emerge in Robin--Rolland simulations, which contain no pulsing at all, demonstrating that the avalanche behavior is governed by surface geometry and evaporation-field heterogeneity rather than by details of the pulsing mechanism.
Correlated evaporation is known to occur even outside pulse-synchronized events, as shown by delayed and background co-evaporation signatures in both laser- and voltage-pulsed APT datasets~\cite{kruska2015background, schiester2025out} and by direct current field sequences in early field ion microscopy work~\cite{moore1968field}.

Laser-pulsed operation can introduce transient thermal stresses or carrier excitation, especially in semiconductors, but these effects are absent in our voltage-pulsed datasets. In laser operation the pulse train predominantly modulates the instantaneous evaporation rate without modifying the long-range electrostatic interactions or the dynamics that generate cascades. This interpretation is consistent with recent results on driven elastic interfaces~\cite{savolainen2023velocity, makinen2025crack}, where oscillatory driving affects only the instantaneous velocity while leaving avalanche statistics and roughening behavior unchanged. Thus, pulsing affects timing but not the universality class of the underlying depinning dynamics.

\subsection{Compound Poisson process}

When arising from a Poisson process, the number of hits $N_{\rm m}$ during a pulse is characterized by the average hit rate $\langle \mathrm{d}N/\mathrm{d}n \rangle$ and has the probability distribution
\begin{equation} \label{eq:poisson_process}
    p_{\rm P}(N_{\rm P}) = \frac{\left\langle \frac{\mathrm{d} N}{\mathrm{d} n} \right\rangle^{N_{\rm P}}}{N_{\rm P}!} e^{-\left\langle \frac{\mathrm{d} N}{\mathrm{d} n} \right\rangle} .
\end{equation}
If each evaporated atom (i.e.~detector hit) can trigger the evaporation of an additional atom with probability~$p_{\rm b} \in (0, 1)$, the number of hits in this subcritical Galton–Watson (GW) branching process~\cite{watson1875probability} is given by
\begin{equation} \label{eq:branching_process_distribution} 
	p_{\rm GW}(N_{\rm m}) = (1-p_{\rm b}) p_{\rm b}^{N_{\rm m}-1} \propto e^{-N_{\rm m}/N_0}, 
\end{equation}
with characteristic size $N_0 = -(\ln p_{\rm b})^{-1}$.
In the compound Poisson process we are considering, each of the hits from the Poisson process (Eq.~\ref{eq:poisson_process}, $N_{\rm P} > 0$) triggers a GW branching process where the number of atoms evaporated has the distribution given by Eq.~\ref{eq:branching_process_distribution}.
Each evaporation then generates a cluster of size $X = 1 + N_{\rm t}$ where $N_{\rm t}$ is the number of triggered evaporations (distribution given by Eq.~\ref{eq:branching_process_distribution}).
The total number of hits during a pulse is then $N_{\rm m} = \sum_{i=1}^{N_{\rm P}} X_i$.

To compute the full distribution of multihit counts
we use a recursive method~\cite{klugman2012loss}, starting from the pure Poisson behavior for $N_{\rm m} = 0$, $p(N_{\rm m} = 0) = e^{-\left\langle \frac{\mathrm{d} N}{\mathrm{d} n} \right\rangle}$, and the subsequent values arising from
\begin{equation}
    p(N_{\rm m}) = \frac{\left\langle \frac{\mathrm{d} N}{\mathrm{d} n} \right\rangle}{N_{\rm m}} \sum_{k=1}^{N_{\rm m}} k (1-p_{\rm b}) p_{\rm b}^{k-1} p(N_{\rm m}-k) .
\end{equation}

\subsection{Spatiotemporal correlations}

The probability distribution of detector distance~$p(\Delta r)$ is obtained by averaging over all the detector hits (indexed by~$i$) and the subsequent ones (indexed by~$j$) in a time window considered. This is done by counting the number of detector hits $N(r_1, r_2)$ in an annulus of radii $r_1$ and $r_2$, normalized by the annulus area
\begin{equation}
    p(\Delta r) \mathrm{d} r \propto
    \frac{N(\Delta r, \Delta r + \mathrm{d} r)}{\pi \left[ \left( \Delta r + \mathrm{d} r \right)^2 - \Delta r^2 \right]}
    = \frac{N(\Delta r, \Delta r + \mathrm{d} r)}{2 \pi \Delta r \mathrm{d} r} .
\end{equation}

The pulse interval windows used in Fig.~\ref{fig:correlation} are centered around the values indicated by the plot colors (corresponding to the values shown in the colorbar). The widths of the windows increase logarithmically, giving a linear spacing in the logarithmic colorbar.
The same procedure is followed for sequence number intervals~$\Delta s$.

\subsection{Simulation of field evaporation}

Field evaporation was simulated using a meshless framework called the Robin--Rolland model which is a method introduced by Rolland \emph{et al.}~\cite{rolland2015meshless} and is based on Robin's electrostatic equation~\cite{robin1886distribution}. Unlike mesh-based approaches~\cite{vurpillot2015modeling}, this method evaluates the surface charge distribution directly over the conducting surface of the tip, enabling atomic-scale modeling of the electrostatic environment without requiring volumetric discretization.

The simulated specimen consists of a hemispherical cap atop a cylindrical shaft (radius 80~nm, lattice parameter 1~nm, shaft angle~$1.5^\circ$), cut out from a perfect face-centered cubic~(fcc) crystal oriented along the [001] direction. The tip is aligned with the $z$-axis and a virtual detector (30~cm $\times$ 30~cm) is placed 10~cm along the $z$-axis from the tip apex. To introduce material heterogeneity, 5\% of the atoms are randomly assigned a higher evaporation field (in the ratio 15:8 or approximately double compared to the lower field), while the remaining atoms are assigned the lower value, following previous approach by Ref.~\cite{vurpillot2001new}.

A constant voltage of 1000~V is applied to induce surface charge. At each iteration, the atom with the highest local charge---corresponding to the highest local electric field---is selected for evaporation. Ion trajectories are computed using classical mechanics for a charged particle in an electric field. Near the surface, where strong local field gradients dominate, trajectories are resolved with fine spatial steps to accurately capture early deflections. Beyond ~8000 nm (100 tip radii), where the field becomes approximately uniform, trajectories are extrapolated to the detector to reduce computational cost.

After each evaporation event, the surface charge distribution is recalculated, and the next atom is selected. Ion positions on the detector are recorded along with relevant atomic properties.

\end{document}


\title{Supplemental Material: Intermittent bursts of ions in atom probe tomography}
\author{Tero Mäkinen}
\email{tero.j.makinen@aalto.fi}
\affiliation{Aalto University, Department of Applied Physics, PO Box 15600, 00076 Aalto, Espoo, Finland}
\author{Aslam Shaikh}
\affiliation{Aalto University, Department of Applied Physics, PO Box 15600, 00076 Aalto, Espoo, Finland}
\author{Marouane Mejres}
\affiliation{Univ. Rouen Normandie, INSA Rouen Normandie, CNRS, Normandie Univ., GPM UMR 6634, F-76000 Rouen, France}
\author{Allisson Saiter-Fourcin}
\affiliation{Univ. Rouen Normandie, INSA Rouen Normandie, CNRS, Normandie Univ., GPM UMR 6634, F-76000 Rouen, France}
\author{Nicolas Delpouve}
\affiliation{Univ. Rouen Normandie, INSA Rouen Normandie, CNRS, Normandie Univ., GPM UMR 6634, F-76000 Rouen, France}
\author{Fran\c cois Vurpillot}
\affiliation{Univ. Rouen Normandie, INSA Rouen Normandie, CNRS, Normandie Univ., GPM UMR 6634, F-76000 Rouen, France}
\author{Mikko J. Alava}
\affiliation{Aalto University, Department of Applied Physics, PO Box 15600, 00076 Aalto, Espoo, Finland}
\affiliation{NOMATEN Centre of Excellence, National Center for Nuclear Research, ul. A. Soltana 7, 05-400 Swierk/Otwock, Poland}
\author{Ivan V. Lomakin}
\affiliation{Aalto University, Department of Applied Physics, PO Box 15600, 00076 Aalto, Espoo, Finland}
\date{\today}

\begin{abstract}
This supplemental material includes additional analysis of the detector multihits, experimental and simulation results for a single component system, discussion on the analogies with earthquakes as well as continuous time random walks, additional results and discussion on the waiting time distributions (species-resolved waiting times, behavior at short and long durations, as well as the behavior of the mean value), estimates of the multitype Hawkes process parameters, and additional experiments on different materials showing the same behavior seen in the main paper.
\end{abstract}

\maketitle

\section{Multihit analysis}

\begin{figure}[tb!]
    \centering
    \includegraphics[width=\columnwidth]{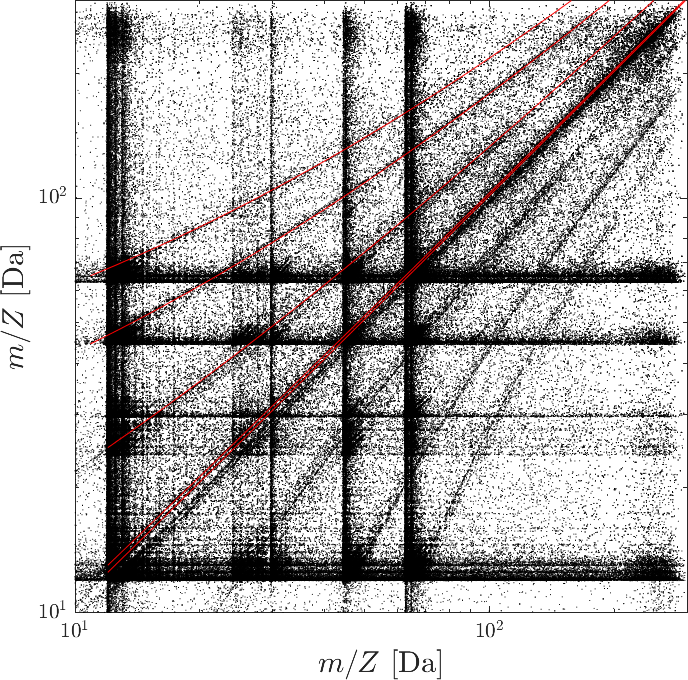}
    \caption{The multihit correlation diagram for each ion pair participating in a multihit. The red lines are fits to Eq.~\ref{eq:tracks} corresponding to specific ion pairs.}
    \label{fig:multihit_correlation}
\end{figure}

In the main paper the multihits are simply analyzed as a compound Poisson process, where the cluster sizes arise from a subcritical Galton--Watson branching process. A more commonly used analysis in the atom probe tomography community would be for example the use of multihit correlation diagrams~\cite{saxey2011correlated} (see Fig.~\ref{fig:multihit_correlation}). In these diagrams all the multihits are paired up, and the mass-to-charge ratios $m/Z$ of these pairs are plotted, resulting in a diagonally symmetric plot.

The first thing to notice from this correlation diagram is the absence of dissociation tracks~\cite{saxey2011correlated}. This means that all the multihits consist of separately evaporated ions, not clusters that dissociate on their way to the detector.

However there are other types of tracks in the plot.
These slightly curved diagonal tracks arise from two ions with different $m/Z$ ratios concomitantly field evaporating, but being delayed relative to the pulse~\cite{meisenkothen2015effects}.
This delay gives the apparent $m/Z$ values shown in Fig.~\ref{fig:multihit_correlation}, denoted by $\left(\frac{m}{Z}\right)_1$ and $\left(\frac{m}{Z}\right)_2$ where we have have arbitrarily chosen index 2 to correspond to the $y$-axis. 
The equation describing these tracks~\cite{meisenkothen2015effects}
\begin{align} \label{eq:tracks}
    \left(\frac{m}{Z}\right)_2 = &\left(\frac{m}{Z}\right)_1 + 2 \sqrt{\left(\frac{m}{Z}\right)_1} \left( \sqrt{\left(\frac{m}{Z}\right)_2^{\rm true}} - \sqrt{\left(\frac{m}{Z}\right)_1^{\rm true}} \right) \nonumber \\
    &+ \left(\frac{m}{Z}\right)_1^{\rm true} + \left(\frac{m}{Z}\right)_2^{\rm true} - 2 \sqrt{\left(\frac{m}{Z}\right)_1^{\rm true} \left(\frac{m}{Z}\right)_2^{\rm true}},
\end{align}
where $\left(\frac{m}{Z}\right)_1^{\rm true}$ and $\left(\frac{m}{Z}\right)_2^{\rm true}$ correspond to the true mass-to-charge ratios of the ion pair, 
produces the red lines shown in Fig.~\ref{fig:multihit_correlation}. 
The values used here are 
$\left(\frac{m}{Z}\right)_1^{\rm true} = 12$~Da with 
$\left(\frac{m}{Z}\right)_2^{\rm true}$ taking values of 12.5~Da, 13~Da and 25~Da,
and 
$\left(\frac{m}{Z}\right)_1^{\rm true} = 10.9$~Da with 
$\left(\frac{m}{Z}\right)_2^{\rm true}$ taking values of 44.5~Da and 65~Da.
These mass-to-charge ratios correspond to the ion pairs
($^{24}$Mg$^{2+}$,~$^{25}$Mg$^{2+}$), 
($^{24}$Mg$^{2+}$,~$^{26}$Mg$^{2+}$), 
($^{24}$Mg$^{2+}$,~$^{25}$Mg$^{+}$), 
($^{24}$Mg$^{3+}$,~$^{65}$Cu$^{+}$), and
($^{24}$Mg$^{3+}$,~$^{89}$Y$^{2+}$).

\FloatBarrier

\section{Single component system}

To compare the multicomponent system presented in the main paper with a single component system, we have also analyzed a pure Ni sample.
Additionally, we have performed the exact same simulation as the one used in the main paper, but for a single component system where all the atoms have the lower evaporation field.

\begin{figure}[tb!]
    \centering
    \begin{tikzpicture}
        \node[inner sep=0pt, anchor=west] (img) at (0, 0) {\includegraphics[width=\columnwidth]{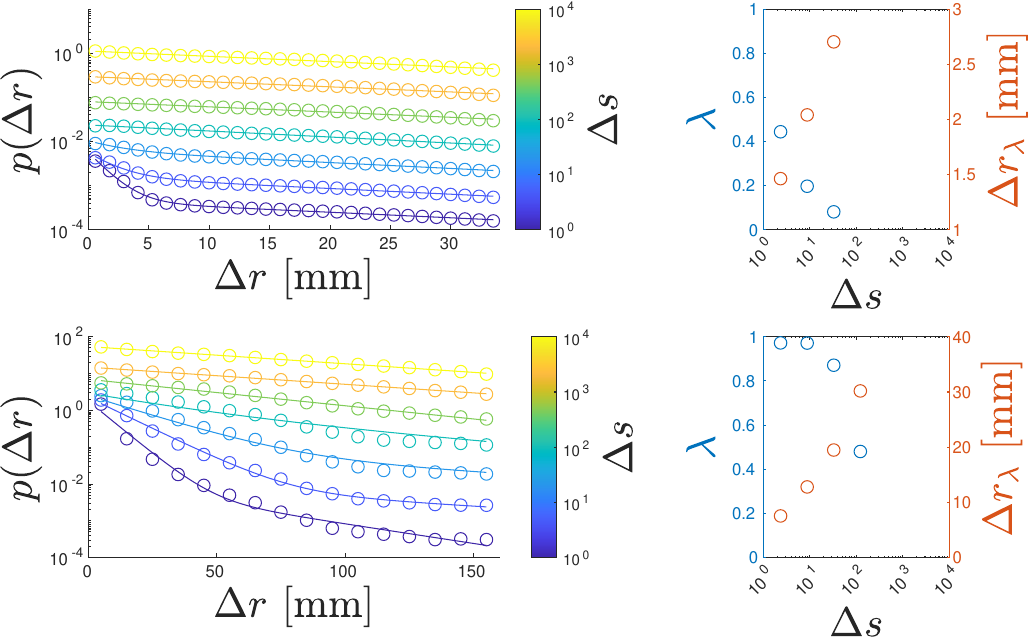}};
        \node[inner sep=0pt, anchor=south west] (alabel) at (0, 0.26\columnwidth) {\textbf{a})};
        \node[inner sep=0pt, anchor=south west] (blabel) at (0.65\columnwidth, 0.26\columnwidth) {\textbf{b})};
        \node[inner sep=0pt, anchor=south west] (clabel) at (0, -0.05\columnwidth) {\textbf{c})};
        \node[inner sep=0pt, anchor=south west] (dlabel) at (0.65\columnwidth, -0.05\columnwidth) {\textbf{d})};
    \end{tikzpicture}
    \caption{
    \textbf{a})~Same as Fig.~3c of the main paper but for a pure Ni sample. The lines are fits to Eq.~1 of the main paper.
    \textbf{b})~The evolution of the~$\lambda$ and $\Delta r_\lambda$ parameters of Eq.~1 of the main paper as a function of the sequence number interval for the Ni sample.
    \textbf{c})~Same as panel~a but for the simulations of an uniform system.
    \textbf{d})~Same as panel~b but for the simulations of an uniform system.
    }
    \label{fig:single_component}
\end{figure}

The spatiotemporal correlations observed are shown in Fig.~\ref{fig:single_component}, which presents the same information as Fig.~3 of the main paper (for simplicity only for $\Delta s$). One can clearly see (Fig.~\ref{fig:single_component}a-b) that there are slight spatiotemporal correlations (with $\lambda \approx 0.5$ at short timescales), but the extent of correlations is much smaller than in the MgCuY(Mn) system. In pure Ni the spatial extent is around half, but more importantly, the correlations range only up to 100 evaporations, compared to 1000 in MgCuY(Mn).
Similarly in the simulations (Fig.~\ref{fig:single_component}c-d) the temporal range of the correlations is lower than in the binary system. The behavior is slightly different, as at lower timescales the correlations are strong, but then decay rapidly at around $\Delta s \approx 10^2$.

One can explain these residual correlations by remembering that the experimental system is not truely a single component system, as there can be different isotopes and charge states. Additionally, some surface structures (such as terraces) can induce spatiotemporal correlations to the data. In the simulations the effect of these surface structures is expected to be greater, as the smaller system size makes the relative effect of these larger.
 
\section{Analogy to earthquakes}

The main text mentions earthquakes as a known example of a Hawkes process. Earthquakes have power-law distributed magnitudes, which enables the determination of mainshocks with some criteria, e.g.~as events with a magnitude exceeding a certain threshold. The events following the mainshock with a lower magnitude can then be deemed as aftershocks, and the events preceeding the mainshock (with a lower magnitude) as foreshocks.
The aftershock rates then follow the Omori–-Utsu law~\cite{omori1894on, utsu1995centenary}
\begin{equation} \label{eq:omori} 
    \frac{\mathrm{d} N}{\mathrm{d} t} \propto (t - t_{\rm MS} + c_{\rm OU})^{-\rho} ,
\end{equation} 
where $t_{\rm MS}$ denotes the occurrence time of the mainshock, 
$\rho$ is the Omori--Utsu exponent, and
$c_{\rm OU}$ is a regularization constant to avoid the divergence at $t=t_{\rm MS}$.
This has an analogous form to our temporal triggering kernel introduced in the main paper, and is indeed the temporal kernel in the ETAS model. The waiting time distribution (Eq.~3 of the main paper) is therefore the same.

\section{Analogy to continuous time random walks}

As mentioned in the main text, the Hawkes process is mathematically equivalent to a continuous time random walk~(CTRW).
For a single CTRW walker, the position after $k$ steps is $\bm{r}_k = \sum_{i=1}^k \bm{\xi}_i$ where $\bm{\xi}$ is a variable-size step whose size is drawn from a distribution with a probability density $\phi$. The time taken for this is $t_k = \sum_{i=1}^k \tau_i$ where $\tau$ is the waiting time given by the distribution $\psi$. It is natural to assume independent and identically distributed step sizes and waiting times (no $i$ dependence).

Following the spirit of Ref.~\cite{scher1975anomalous}, we can define
the arrival density $Q(\bm{r}, t)$, i.e.~the probability that the walker is at $\bm{r}$ at time $t$ (starting from the origin at $t=0$) as
\begin{equation}
    Q(\bm{r}, t) = \delta(\bm{r}) \delta(t) + \left( \psi \phi \ast Q \right)(\bm{r}, t)
\end{equation}
where the convolution is defined as $f \ast g = \int_0^t \int_A 
    f(\bm{\xi}, \tau) g(\bm{r}-\bm{\xi}, t-\tau) \mathrm{d} \bm{\xi} \mathrm{d}\tau$
and the spatial integral is taken over the whole detector area $A$ considered.
Taking a Fourier transform (denoted by $\widehat{Q}$) in space and Laplace transform (denoted by $\widetilde{Q}$) in time 
easily gives the solution (in the transformed space)
\begin{equation}
    \widehat{\widetilde{Q}}(\bm{\kappa}, \zeta) 
    = \frac{1}{1 - \widetilde{\psi}(\zeta)
    \widehat{\phi}(\bm{\kappa})} .
\end{equation}\\

This can be compared with the Hawkes process.
To get the local number of all descendants of a single event (at the origin) $N(\bm{r}, t)$, we can again write it as a convolution of the triggering kernel with the descendants
\begin{equation}
    N(\bm{r}, t) = \delta(\bm{r}) \delta(t) + \left( \Phi \ast N \right)(\bm{r}, t) .
\end{equation}
Similarly, taking a Fourier transform in space and Laplace transform, and solving for the transformed $N$ gives
\begin{equation}
    \widehat{\widetilde{N}} = \frac{1}{1-\widehat{\widetilde{\Phi}}} .
\end{equation}
For a separable kernel $\widehat{\widetilde{\Phi}} = p_{\rm b}^\Phi \widetilde{\Phi_{t}} \widehat{\Phi_{\bm{r}}}$ and the equivalency between Hawkes processes and CTRWs is clear.
Including the background rate in the Hawkes process is equivalent to considering $M$ independent CTRWs which would contribute a constant background.

However, when extending the Hawkes processes to multitype Hawkes processes, the equivalency becomes more difficult.
In the Hawkes processes the branching ratios being species-dependent is easy to understand, but the equivalent construction in the CTRW sense would require complicated interactions between the walkers.
Therefore we have chosen the triggering picture of Hawkes processes as the one in the main text.

\begin{figure}[tb!]
	\centering
    \begin{tikzpicture}
        \node[inner sep=0pt, anchor=south west] (img1) at (0, 0.01\columnwidth) {\includegraphics[width=\columnwidth]{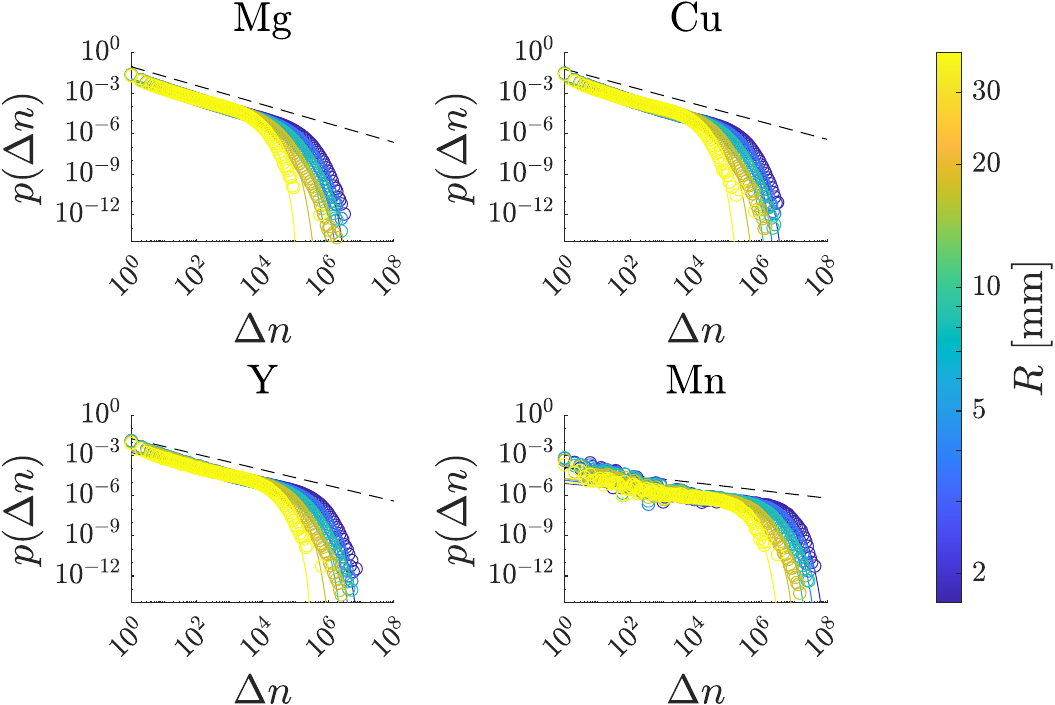}};
        \node[inner sep=0pt, anchor=south west] (c_label) at (0, 0.635\columnwidth) {\textbf{a})};
        \node[inner sep=0pt, rotate=-14] (mg_exp) at (0.33\columnwidth, 0.585\columnwidth) {$\Delta n^{-0.70}$};
        \node[inner sep=0pt, anchor=south west] (d_label) at (0.41\columnwidth, 0.635\columnwidth) {\textbf{b})};
        \node[inner sep=0pt, rotate=-5] (mn_exp) at (0.74\columnwidth, 0.235\columnwidth) {$\Delta n^{-0.29}$};
        \node[inner sep=0pt, anchor=south west] (e_label) at (0, 0.295\columnwidth) {\textbf{c})};
        \node[inner sep=0pt, rotate=-13] (cu_exp) at (0.74\columnwidth, 0.585\columnwidth) {$\Delta n^{-0.65}$};
        \node[inner sep=0pt, anchor=south west] (f_label) at (0.41\columnwidth, 0.295\columnwidth) {\textbf{d})};
        \node[inner sep=0pt, rotate=-12] (y_exp) at (0.33\columnwidth, 0.24\columnwidth) {$\Delta n^{-0.58}$};
    \end{tikzpicture}
	\caption{The species-resolved pulse interval distributions in the experiments where different sized spatial regions (radius~$R$) are considered. The species are 
    \textbf{a})~Mg, 
    \textbf{b})~Cu, 
    \textbf{c})~Y, 
    and \textbf{d})~Mn.
    The solid lines are fits to~Eq.~3 of the main paper and the dashed line shows the pure power-law behavior with the fitted exponent.
    }
	\label{fig:supp_omori}
\end{figure}

\section{Waiting time distributions}

\subsection{Species-resolved waiting time distributions}

When looking at the waiting times between detector hits of a single atomic species (Fig.~\ref{fig:supp_omori}), one sees the same power-law behavior with an exponential-like cutoff (the cutoff changing with the radius $R$ of the considered area). The behavior of the exponent and the cutoff has been detailed in the main paper. The species with the lowest concentration, Mn, shows behavior that is very close to pure exponential behavior (low exponent in the power-law region). At short intervals, below the average interval $\left\langle \frac{\mathrm{d} N}{\mathrm{d} n} \right\rangle = 7.7 \cdot 10^2$, Mn also shows enhanced temporal clustering, reflecting a high degree of local correlation. The distinct behavior of Mn may be due to its very low concentration. 

\begin{figure}[tb!]
    \centering
    \includegraphics[width=\columnwidth]{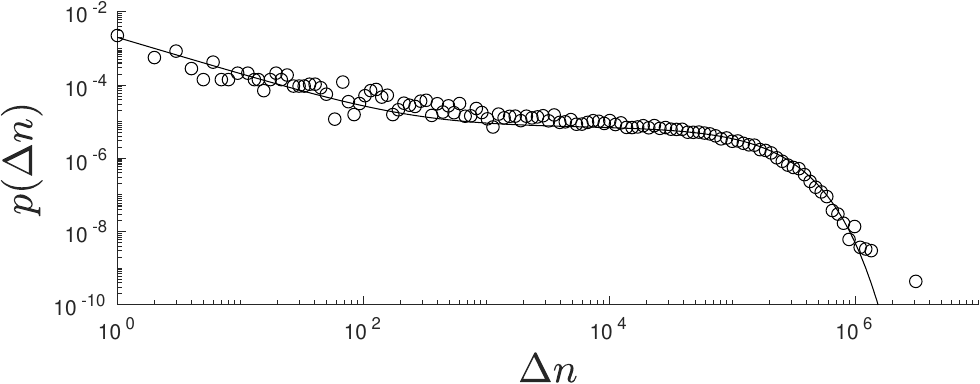}
    \caption{The pulse interval distribution for the Mn hits in the largest local regions ($R = 37.5$~mm). The solid line is a fit to the model shown in Eq.~\ref{eq:sornette}.}
    \label{fig:sornette}
\end{figure}

\subsection{Short duration behavior}

The analysis of the pulse interval distributions in the main paper follows the standard approach where the distribution has a power-law form with an exponential cutoff~\cite{bak2002unified, christensen2002unified, corral2003local}. This arises from the power-law temporal kernel combined with a Poissonian background rate~\cite{baro2013statistical, makinen2020collective}. In this approach the observed exponent of the pulse interval distribution $1-\nu$ is connected to the exponent of the kernel $\varrho$ through the relation $\varrho = 1 + \nu$, which comes from accounting for all the triggered events, not just primary ones characterized by the temporal kernel~\cite{sornette1999renormalization}.

However, alternative approaches exist.
By again considering a background Poisson process, but combining it with a branching process where each event triggers new events with a rate given by the temporal kernel~\cite{sornette1999renormalization, saichev2006universal, saichev2007theory, sornette2008solution} yields the full probability distribution~\cite{saichev2006universal}
\begin{align} \label{eq:sornette}
    p(\Delta n) = \bigg( &\frac{p_{\rm b} (1-p_{\rm b}) (\rho-1) c_{\Phi}^{\varrho-1}}{\omega} \Delta n^{-\varrho} + \nonumber\\
    &\left[ 1 - p_{\rm b} + p_{\rm b} c_{\Phi}^{\varrho-1} \Delta n^{-(\varrho-1)} \right]^2 \bigg) \\
    &\exp\left[ - \omega \Delta n - \frac{p_{\rm b}}{1-p_{\rm b}} \frac{\omega c_{\Phi}^{\varrho-1}}{2-\varrho} \Delta n^{2-\varrho} \right] \nonumber
\end{align}
where $\omega$ is the background rate.
The equation describes a power-law behavior at short intervals with the exponent $\varrho$, and differing behavior at longer intervals. 

This short duration behavior seems to be closer to the behavior seen with pulse intervals between Mn hits. The fit to Eq.~\ref{eq:sornette} for $R=37.5$~mm is shown in Fig.~\ref{fig:sornette} and the fitted parameter values are
$p_{\rm b} = 0.998$,
$\varrho = 1.002$,
$c_{\Phi} = 0.978$, and
$\omega = 1.5 \cdot 10^{-8}$.
However, as the pulse interval distributions for species other than Mn (or for all the species combined) do not show this differing short duration behavior, Eq.~\ref{eq:sornette} is not able to model their behavior.
Due to this---and the fact that Mn is present in the sample only in a very small quantity---we have chosen the simple model for the analysis presented in the main paper. 

\begin{figure}[tb!]
    \centering
    \includegraphics[width=\columnwidth]{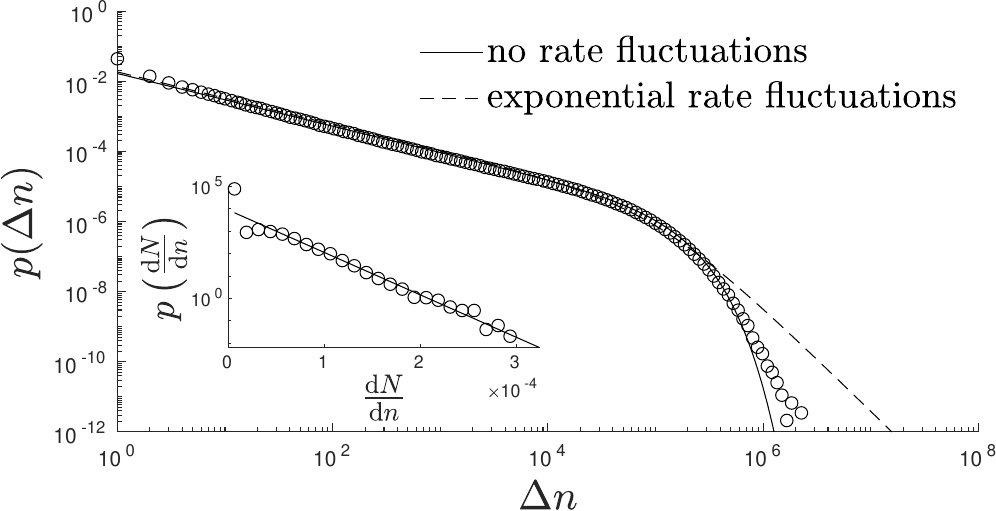}
    \caption{The waiting time distribution for the smallest local regions, and the fit without considering the fluctuations in the event rate (as shown in Fig.~4a of the main paper). The dashed line then shows the fit when one includes exponentially distributed rate fluctuations. The inset shows the distribution of the local event rates (in windows of size $R=1.7$~mm and duration $10^6$ pulses) and an exponential fit.}
    \label{fig:rate_fluctations}
\end{figure}

\subsection{Tail behavior}

The behavior of the long duration tail of the pulse interval distributions sometimes does not exactly follow the exponential form of the cutoff function (see Fig.~4a of the main paper and Figs.~\ref{fig:supp_omori} and \ref{fig:rate_fluctations}). As the tail behavior arises from the background rate, the anomalous tail behavior arises from the fluctuations in the background rate~\cite{baro2013statistical, makinen2020collective}, more specifically
\begin{equation} \label{eq:rate_fluctuations}
    p(\Delta n) = \int_{\omega_{\rm min}}^{\omega_{\rm max}} p(\omega) p(\Delta n \, | \, \omega) \mathrm{d} \omega
\end{equation}
where $p(\omega)$ is the distribution of the background rates (which range from $\omega_{\rm min}$ to $\omega_{\rm max}$), and $p(\Delta n \, | \, \omega)$ is the waiting time distribution conditional to a given background rate. Based on the temporal kernel we choose $p(\Delta n \, | \, \omega) \propto \Delta n^{-(1-\nu)}$ and by simple dimensionality considerations include the background rate by setting $ p(\Delta n \, | \, \omega) \propto \omega^{\nu} \Delta n^{-(1-\nu)} \exp\left( - \frac{\omega}{C} \Delta n \right) $ where the cutoff is proportional to the background rate with some proportionality constant $C$. In principle the cutoff function could be something else than the exponential.

Taking the waiting time distribution with the smallest $R$ as an example, we can see (Fig.~\ref{fig:rate_fluctations}) that the tail does not exactly follow the fit $p(\Delta n) \propto \Delta n^{-(1-\nu)} e^{-\Delta n / \Delta n_{\rm c}}$. 
We can then compute the local event rates $\frac{\mathrm{d} N}{\mathrm{d} n}$ in consecutive windows of $10^6$ pulses, look at their distribution (inset of Fig.~\ref{fig:rate_fluctations}), and assume that the background rates vary in a similar manner.
We observe exponentially distributed background rates, i.e. the normalized distribution being $p(\omega) \propto \omega e^{-\omega/\omega_0}$ and $\omega_0 = 2.3 \cdot 10^{-5}$. The extra factor $\omega$ comes from effect of the rate to the sampling (as we sample events, not rates).
Using Eq.~\ref{eq:rate_fluctuations}, with the limits $\omega_{\rm min} \to 0$ and $\omega_{\rm max} \to \infty$ for simplicity, one can then arrive at
\begin{equation}
    p(\Delta n) \propto \left( \frac{C}{\omega_0} + \Delta n \right)^{-(2+\nu)} \Delta n^{-(1-\nu)}
\end{equation}
which takes into account the exponential rate fluctuations. The cutoff function is now a power-law with the exponent $-(2+\nu)$ for $\Delta n \gg C/\omega_0$.
This clearly overestimates the probability of long waiting times, and the true behavior is somewhere in between no fluctuations and these exponential fluctuations. One can see that the rate distribution deviates from the pure exponential behavior at the smallest rates. This then effectively increases the effect of low rates (i.e. long waiting times) and diminishes the effect of the exponential tail, leading to the behavior we see.

\begin{figure}[tb!]
    \centering
    \begin{tikzpicture}
        \node[inner sep=0pt, anchor=south west] (img) at (0, 0) {\includegraphics[width=\columnwidth]{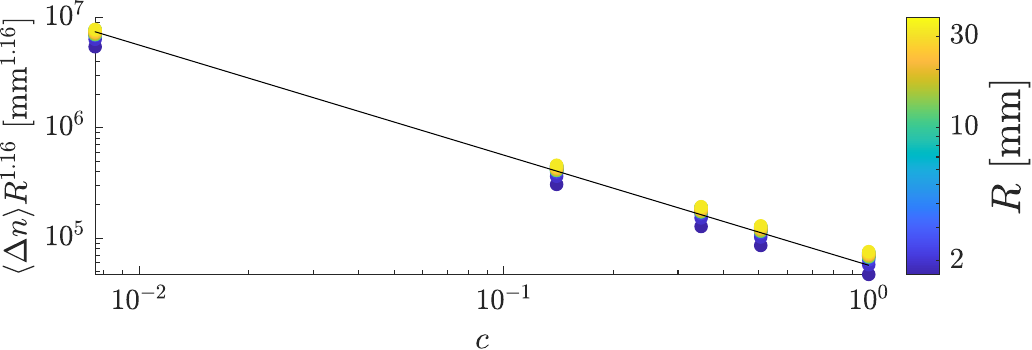}};
        \node[inner sep=0pt, anchor=south west, rotate=-17] (label) at (0.21\columnwidth, 0.28\columnwidth) {$\langle \Delta n \rangle \propto R^{-1.16} c^{-1}$};
    \end{tikzpicture}
    \caption{The scaling collapse of $\langle \Delta n \rangle R^{d_{\rm f}}$ as a function of the concentration $c$. The black line shows the $\langle \Delta n \rangle$ scaling with the fractal dimension of the cluster and the reciprocal of the concentration.}
    \label{fig:mean_scaling}
\end{figure}

\subsection{Behavior of the mean value}

The mean value of the waiting time is given simply by the definition of the expected value
\begin{equation}
    \langle \Delta n \rangle = \frac{\int_1^\infty \Delta n \Delta n^{-(1-\nu)} \exp\left( - \frac{\Delta n}{\Delta n_{\rm c}} \right) \mathrm{d} \Delta n}{\int_1^\infty \Delta n^{-(1-\nu)} \exp\left( - \frac{\Delta n}{\Delta n_{\rm c}} \right) \mathrm{d} \Delta n}
\end{equation}
which can be computed using the upper incomplete Gamma function $\Gamma(s, x) = \int_x^\infty t^{s-1} e^{-t} \mathrm{d} t$ to yield
\begin{equation} \label{eq:mean_scaling}
    \langle \Delta n \rangle 
    = \frac{\Gamma\left(1+\nu, \frac{1}{\Delta n_{\rm c}}\right)}{\Gamma\left(\nu, \frac{1}{\Delta n_{\rm c}} \right)} \Delta n_{\rm c} 
    \xrightarrow[\Delta n_{\rm c} \gg 1]{}
    \nu \Delta n_{\rm c} .
\end{equation}

A natural assumption would be that the mean rate (reciprocal of the mean pulse interval) is proportional to the atomic species concentration $\langle \Delta n \rangle^{-1} \propto c$. Additionally, based on Eq.~\ref{eq:mean_scaling}, one would expect the mean pulse interval to scale with the radius~$R$ in a similar way as the cutoff scale $\Delta n_{\rm c}$. Indeed, we do see a collapse to $c^{-1}$ when plotting $\langle \Delta n \rangle R^{d_{\rm f}}$ as a function of~$c$ (Fig.~\ref{fig:mean_scaling}).

Based on all this, we can relate the exponent of the waiting time distribution to the atomic species concentration. Solving Eq.~\ref{eq:mean_scaling} for~$\nu$, and substituting the known scaling of the mean pulse interval and the cutoff scale, yields
\begin{equation}
    \nu \approx
    \frac{\langle \Delta n \rangle}{\Delta n_{\rm c}}
    \propto
    \frac{R^{-d_{\rm f}} c^{-1}}{R^{-d_{\rm f}} c^{-\beta}}
    = c^{\beta-1} .
\end{equation}


\begin{figure}[tb!]
    \centering
    \begin{tikzpicture}
        \node[inner sep=0pt, anchor=south west] (img) at (0, 0) {\includegraphics[width=\columnwidth]{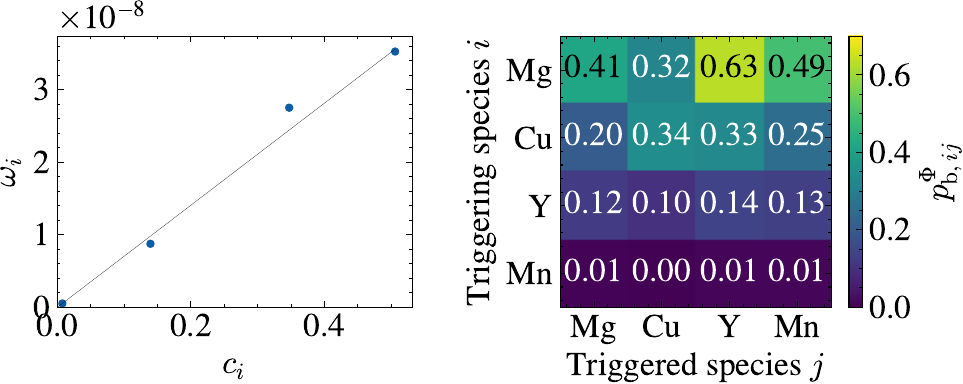}};
        \node[inner sep=0pt, anchor=south west] (alabel) at (0, 0.36\columnwidth) {\textbf{a})};
        \node[inner sep=0pt, anchor=south west] (blabel) at (0.45\columnwidth, 0.36\columnwidth) {\textbf{b})};
    \end{tikzpicture}
    \caption{
    \textbf{a})~The background rates~$\omega_i$ of different atomic species~$i$ in the multitype Hawkes construction~(Eq.~\ref{eq:SM_intensity}) plotted against their final compositions in the sample~$c_i$.
    The black line is linear relation $\omega_i \propto c_i$.
    \textbf{b})~The branching probability matrix $p_{{\rm b}, ij}^\Phi$ of the same construction.
    }
    \label{fig:hawkes}
\end{figure}

\section{Multitype Hawkes process parameters}

We have fitted the multitype Hawkes process described in the main text, namely
\begin{equation}
    \Omega_i(\bm{r}, n) = \omega_i + \sum_j \sum_{k_j} \Phi_{ij}(\| \bm{r} - \bm{r}_{k_j} \|, n - n_{k_j})
\label{eq:SM_intensity}
\end{equation}
with $\Phi_{ij} = p_{{\rm b}, ij}^\Phi \Phi_{\bm{r}} \Phi_n$
where the (normalized) kernels are $\Phi_n(\Delta n) = \nu\, c_\Phi^{\nu} (\Delta n + c_\Phi)^{-(1+\nu)} $
and $\Phi_r(\Delta r) = \left( {2\pi\ell_r^2} \right)^{-1} e^{-\Delta r/\ell_r}$ (consistent with Eq.~1 of the main text).
Here $\omega_i$ is the background rate density of species $i$ (per unit detector area per pulse), and $p_{{\rm b}, ij}^\Phi$ is the branching ratio matrix: the expected number of species-$i$ hits directly triggered by a single species-$j$ hit.
The characteristic spatial kernel scale $\ell_r$ is set to 1.0~mm, estimated from the spatiotemporal correlation analysis for the shortest time windows in the main text. We use $\nu = 0.27$ for the temporal kernel, estimated from the waiting time distributions, assuming that they show a renormalized exponent $1-\nu$, thus yielding a bare kernel exponent of $1+\nu$. For the regularization constant we use a single pulse delay $c_\Phi = 1$.

The parameters $\omega_i$ and $p_{{\rm b}, ij}^\Phi$ are estimated by expectation-maximization, following Refs.~\cite{zhuang2002stochastic, veen2008estimation, marsan2008extending}. Candidate parent-offspring pairs are restricted to $\Delta r \leq 5$~mm and $\Delta n \leq 10^6$ pulses, which covers the observed correlation ranges. In the expectation step, the probability that a hit is a background event, or was directly triggered by a given earlier hit, is obtained as that term's share of the total intensity of Eq.~\ref{eq:SM_intensity} evaluated at the hit. In the maximization step these probabilities are treated as fractional counts: $\omega_i$ is the summed background probability of species-$i$ hits divided by the observed space-time volume, and $p_{{\rm b}, ij}^\Phi$ is the summed triggering probability from species-$j$ parents to species-$i$ offspring, divided by the total exposure of the species-$j$ hits. The exposure of a hit as a potential parent is the fraction of the kernel mass falling inside the window in which its offspring could have been collected, i.e.~the product of the spatial and temporal kernel integrals truncated at $r_{\mathrm{cut}} = 5$~mm and $n_{\mathrm{cut}} = 10^6$~pulses. These cutoffs cover the observed correlation ranges, and the same truncation is applied to the pair search and to the exposure. The two steps are iterated until the log-likelihood has converged.

We also generated synthetic realizations of the process by an exact branching-process (cluster) algorithm with the same parameters. Using the same method, the branching matrix was recovered with the correct structure, with the absolute magnitudes systematically underestimated by of order 20~\% due to triggering mass falling outside the cutoffs. We therefore note that while the relative structure of $p_{{\rm b}, ij}^\Phi$ is fairly robust result, the absolute values might not be.

The resulting background rates $\omega_i$ scale linearly with the final observed composition, given by concentrations $c_i$ (Fig.~\ref{fig:hawkes}a), which is expected. The values of the branching ratios $p_{{\rm b}, ij}^\Phi$ range from below 0.01 up to 0.63~(Fig.~\ref{fig:hawkes}b) showing a wide range of fertilities. A Mg ion evaporating has a high likelihood of evaporating other species, making Mg ions the pinning sites of the evaporating specimen surface. Same is also true for Cu ions, while the evaporation of Y and Mn ions trigger much less evaporation events. The same picture is seen when taking an opposite view: Mg ions are mostly triggered by other Mg ions, while Cu ions are mostly triggered by Mg or Cu ions.

The spectral radius of $p_{{\rm b}, ij}^\Phi$, given by the maximum of the absolute values of its eigenvalues, is 0.80. This is slightly further away from criticality (spectral radius of unity) than one would expect. However, as explained before, the absolute magnitudes of the values of $p_{{\rm b}, ij}^\Phi$ might be underestimated, therefore also underestimating this spectral radius.\\

In the ideal case one would not just take the $\nu = 0.27$ from the results given by the waiting time distribution, but the bare kernel exponent should be estimated directly from the data.
Following Refs.~\cite{crane2008robust, zaliapin2008clustering, zaliapin2013earthquake}, we select isolated events (no event within $4\times10^5$ pulses inside a 4~mm radius), and estimate the bare kernel from the time to the first following local hit (using a first-passage likelihood with a fixed background hazard). This estimation gives a value close to unity, instead of the expected $1+\nu=1.27$.

However, by generating synthetic data with the kernels mentioned above (i.e.~with the bare kernel with an exponent $1+\nu = 1.27$), and repeating this procedure also yields an exponent around unity, instead of the correct value. This is due to the first-generation offspring escaping the chosen disc, thus allowing later generations to appear as first followers. The exponent of the bare kernel is therefore not resolvable under these conditions. Further exploration of the kernel parameter space, using simulated data, should be performed to fully understand the region where the bare kernel would be identifiable.
We have verified that the general structure of $p_{{\rm b}, ij}^\Phi$ is fairly robust to small changes in $\nu$.

\section{Additional experiments} 

\begin{figure}[!]
    \centering
    \begin{tikzpicture}
        \node[inner sep=0pt, anchor=west] (img) at (0, 0) {\includegraphics[width=\columnwidth]{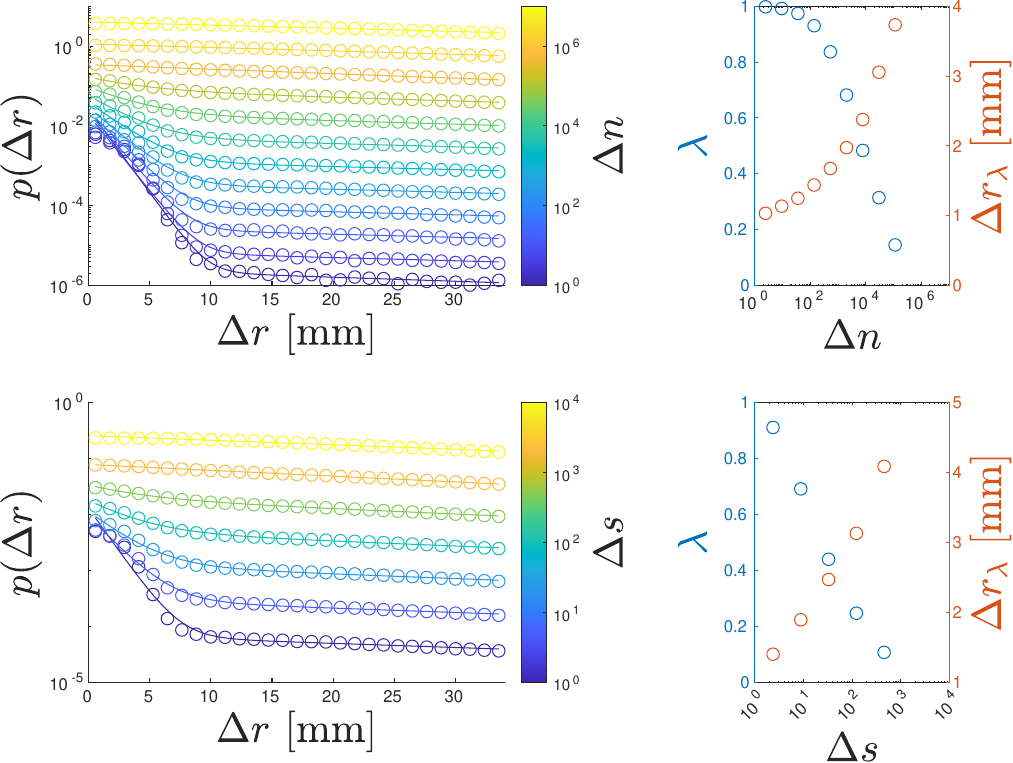}};
        \node[inner sep=0pt, anchor=south west] (alabel) at (0, 0.33\columnwidth) {\textbf{a})};
        \node[inner sep=0pt, anchor=south west] (blabel) at (0.65\columnwidth, 0.33\columnwidth) {\textbf{b})};
        \node[inner sep=0pt, anchor=south west] (clabel) at (0, -0.05\columnwidth) {\textbf{c})};
        \node[inner sep=0pt, anchor=south west] (dlabel) at (0.65\columnwidth, -0.05\columnwidth) {\textbf{d})};
    \end{tikzpicture}
    \caption{Same as the experimental part of Fig.~3 of the main paper but for the FeCrNi sample.
    \textbf{a})~The distribution of detector distances~$\Delta r$ in different pulse number interval windows~$\Delta n$. The lines are fits to Eq.~1 of the main paper.
    \textbf{b})~The evolution of the~$\lambda$ and $\Delta r_\lambda$ parameters of Eq.~1 of the main paper as a function of the pulse number interval.
    \textbf{c})~Same as panel~a but for the sequence number interval~$\Delta s$ windows.
    \textbf{d})~Same as panel~b but for the sequence number intervals.}
    \label{fig:add_fecrni}
\end{figure}

\begin{figure}[tb!]
    \centering
    \begin{tikzpicture}
        \node[inner sep=0pt, anchor=west] (img) at (0, 0) {\includegraphics[width=\columnwidth]{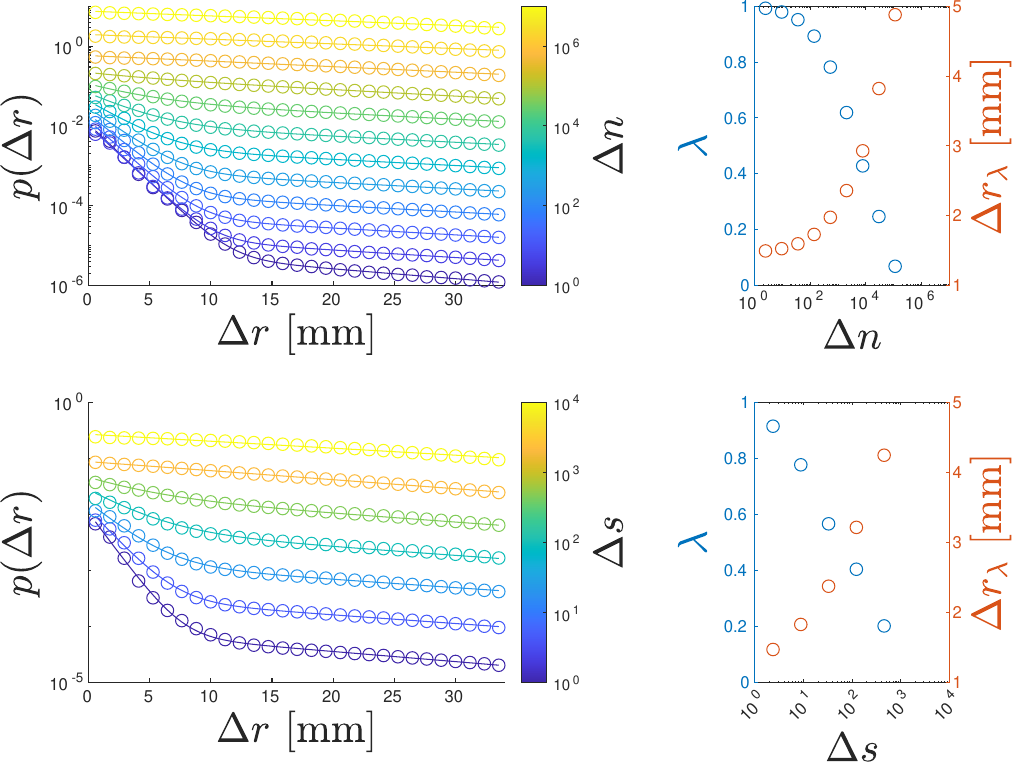}};
        \node[inner sep=0pt, anchor=south west] (alabel) at (0, 0.33\columnwidth) {\textbf{a})};
        \node[inner sep=0pt, anchor=south west] (blabel) at (0.65\columnwidth, 0.33\columnwidth) {\textbf{b})};
        \node[inner sep=0pt, anchor=south west] (clabel) at (0, -0.05\columnwidth) {\textbf{c})};
        \node[inner sep=0pt, anchor=south west] (dlabel) at (0.65\columnwidth, -0.05\columnwidth) {\textbf{d})};
    \end{tikzpicture}
    \caption{Same as Fig.~\ref{fig:add_fecrni} but for the FeBSi sample.}
    \label{fig:add_febsi}
\end{figure}

To illustrate that the effects shown in the main paper for MgCuY(Mn) are not unique to this system, we have included here the same analysis of the spatiotemporal correlations for two other multicomponent materials.
These are Fe${}_{69.4}$Cr${}_{24.7}$Ni${}_{6.0}$~\cite{10.1017/S1431927620001749} (Fig.~\ref{fig:add_fecrni}) and Fe${}_{78.4}$B${}_{12.3}$Si${}_{9.3}$~\cite{klaes2022analytical} (Fig.~\ref{fig:add_febsi}).

The structure of Figs.~\ref{fig:add_fecrni}-\ref{fig:add_febsi} is the same as the experimental part of Fig.~3 of the main paper. The results show a very similar behavior as MgCuY(Mn), characterized by Eq.~1 of the main paper. The correlations span a similar pulse interval, up to $10^6$ pulses (slightly less for FeBSi) or $10^3$ evaporations, for all the different systems. We note that these results clearly are not dependent on the specific microstucture of the system, as MgCuY(Mn) (as well as FeBSi) is a metallic glass, and FeCrNi has a crystalline structure.

%